\documentclass[10pt,a4paper,aps,prb,reprint,nobibnotes,floatfix,superscriptaddress,showpacs]{revtex4-2}
\usepackage[utf8]{inputenc}
\usepackage[english]{babel}
\usepackage{amsfonts}
\usepackage{amsmath}
\usepackage{eucal}
\usepackage{amssymb}
\usepackage{bbold}
\usepackage[dvipsnames,svgnames,table]{xcolor}
\usepackage{graphicx}
\usepackage{fancyhdr}
\usepackage{float}
\usepackage{braket}
\usepackage{float}
\usepackage[caption=false]{subfig}
\usepackage{tikz}  
\usepackage{chngcntr}
\usepackage{ulem}
\usepackage{mathrsfs}
\usepackage[dvipsnames]{xcolor}
\usepackage{hyperref}
\hypersetup{
    pdfstartview={FitH},
    colorlinks=true,    
    linkcolor=NavyBlue, 
    citecolor=Maroon,   
    filecolor=NavyBlue, 
    urlcolor=NavyBlue   
}

\makeatletter
\def\footnoterule{\kern -10pt
    \hrule \@width 100pt \kern 10pt} 
\makeatother

\usepackage{tipa}

\renewcommand{\vec}[1]{\boldsymbol{#1}}
\newcommand{\dd}{\mathrm{d}}

\begin{document}






\title{Curvature-controlled skyrmion motion in modulated nanotubes}  

\def \udp {Facultad de Ingenierìa y Ciencis, CEDENNA, Universidad Diego Portales, Ej\'ercito 441, Santiago, Chile}
\def \fcfm {Departamento de F\'isica, FCFM, Universidad de Chile, Santiago, 8370448, Chile}

\def \brzil {Departamento de F\'isica, Universidade Federal de Viçosa, Av. PH Rolfs s/n, 36570-900, Viçosa, Brazil}

\def \KravLeib {Leibniz-Institut f\"ur Festk\"orper- und Werkstoffforschung, Helmholtzstraße 20, D-01069 Dresden, Germany}

\def \KravBogo {Bogolyubov Institute for Theoretical Physics of the National Academy of Sciences of Ukraine, 03143 Kyiv, Ukraine}

\def \Unip {Facultad de Ciencias, Universidad Nacional de Ingeniería, Av. Túpac Amaru 210, Lima, Perú}

\author{J. I. Costilla}
\affiliation{\brzil}

\author{J. V. Nunes}
\affiliation{\brzil}

\author{M. Castro}
\affiliation{\fcfm}

\author{K. V. Yershov}
\affiliation{\KravLeib}
\affiliation{\KravBogo}

\author{D. Altbir}
\affiliation{\udp}

\author{O. Dolores}
\affiliation{\Unip}

\author{J. W. Alegre}
\affiliation{\Unip}

\author{B. R. Pujada}
\affiliation{\Unip}

\author{V. P. Kravchuk}
\affiliation{\KravLeib}
\affiliation{\KravBogo}

\author{V. L. Carvalho-Santos}
\affiliation{\brzil}
\email{vagson.santos@ufv.br}



\begin{abstract}

The interplay between curvature and soliton dynamics plays a crucial role in non-planar spintronics. In this work, we derive the generalized Thiele equation—incorporating Zhang–Li spin-transfer torque to determine the current-driven dynamics of a Néel skyrmion on a modulated magnetic nanotube. In the zero-damping and zero-current limit, the skyrmion exhibits spontaneous, curvature-induced azimuthal motion. For finite damping and driving currents, the curvature-induced force leads to a critical current $u_\mathrm{c}$ below which the skyrmion becomes axially pinned. Above this threshold, the skyrmion overcomes the curvature potential barrier, following oscillatory trajectories determined by the geometry. These results provide a deeper understanding of how to control skyrmion dynamics in curved magnetic shells.

\end{abstract}
\maketitle

\section{Introduction}
Curvilinear micromagnetism is a subfield of condensed matter physics that analyzes how geometry affects the magnetic properties of low-dimensional systems~\cite{Makarov-Adv,Ref7,Example-1,Streubel,Sheka-APL,Makarovbook}. Over the past decade, introducing curvature and torsion via local bends or twists has been shown to change both magnetic ground states~\cite{Smiljan-JAP,Pylypovsky-PRL,Example-3,Pacheco} and the dynamics of magnetization collective modes~\cite{adma.Pacheco}. Theoretical studies demonstrate that curvature in thin layers induces effective interactions~\cite{Gaididei-PRL,Yershov-Scipost,Sheka-JPA2,Sheka-CP} that exert effective forces on magnetic textures~\cite{Yershov-2015,Korniienko2020,Bittencourt-PRB-D,Yershov2018}. Consequently, these curvature-induced effects modify domain-wall propagation velocities~\cite{Moreno,Cacilhas,Nunes2026}, trigger nonreciprocal spin-wave dispersion~\cite{NRPH1,NRPH2,NRSWPH4,SWNRPH3}, give rise to novel spin-wave modes~\cite{adma.Pacheco,SWC1}, change quasiparticle current-driven transport~\cite{Bittencourt-NanoFut,Yershov-2016}, and establish a direct current--curvature coupling in current-driven spin dynamics~\cite{Bittencourt-Nanoscale,costilla}.

A prominent topological spin texture affected by curvature is the skyrmion, which consists of a localized, swirling spin configurations whose stability can be described in terms of their topology~\cite{Nagaosa2013,Kiselev_2011}. Formally, two-dimensional textures map the planar coordinate space $\mathbb{R}^2$ onto the magnetization unit sphere $S^2$, a mapping characterized by the topological invariant (Pontryagin number) $Q \in \pi_2(S^2) \cong \mathbb{Z}$, given by $Q = (4\pi)^{-1} \iint \mathbf{m} \cdot \left( \partial_x\mathbf{m} \times \partial_y\mathbf{m} \right) \mathrm{d}S$, where $\mathbf{m}(\mathbf{r})$ is the normalized magnetization vector. Magnetic skyrmions can be stabilized in chiral magnets exhibiting the Dzyaloshinskii--Moriya interaction (DMI)~\cite{SKDMI1,SKDMI2,SKDM3}, as well as in centrosymmetric systems through the interplay between magnetic anisotropy and dipolar interactions~\cite{SKNDM1,SKNDM2,SKNDM3,SKNDM4}. Owing to their particle-like behavior and low threshold current densities for moving them~\cite{Fert2013}, skyrmions are promising candidates for a wide range of technological applications~\cite{Fert2017,SkGen2,GenSk1,WANG2022169905}.

The influence of manifold geometry on skyrmion properties has been studied across different regimes. In particular, exchange and DMI-driven curvature-induced effective interactions~\cite{Gaididei-PRL,Sheka-JPA2,Yershov-Scipost,Kravchuk-PRB-Sk} enhance skyrmion stability~\cite{Carvalho-PRB-2020,Berganza2022,Carvalho-JAP,Kravchuk-PRL,Garcia,Albertino,Tejo-ACS,Carvalho-PLA-379}, enabling these configurations to nucleate in magnetic layers even in centrosymmetric materials lacking intrinsic DMI~\cite{Carvalho-PRB-2020,Yang2021}. When the magnetic layer exhibits curvature gradients, effective forces emerge~\cite{Korniienko2020,CarvalhoSantos2021} that can deform the skyrmion profile~\cite{Bichs-LTP}, create pinning potentials~\cite{Korniienko2020,CarvalhoSantos2021}, induce drift effects~\cite{Yershov2022,Coura-JMMM}, and trigger skyrmion automotion~\cite{Yershov2022,Chen_2026}. Furthermore, current--curvature coupling renormalizes both the gyrotropic tensor and the dissipative dyadic tensor, producing additional forces transverse to the current direction that enhance the skyrmion Hall effect~\cite{costilla}.

Although current-driven skyrmion motion has been reported in cylindrical nanotubes~\cite{Wang-PRB-2023,Wang2019,Huo_2019}, the absence of curvature gradients in uniform cylinders yields relatively simple dynamics, restricting skyrmions to helical trajectories along the cylinder axis. Motivated by the effects that spatial variations in mean curvature generate, this work presents the analysis of skyrmion dynamics in diameter-modulated magnetic nanotubes (MNTs). Using the generalized Geodesic Planar Coordinates (GPC) framework combined with micromagnetic simulations, we show that curvature gradients in bulged (BN) and constricted (CN) MNTs produce a position-dependent force $F_1$ that directly governs skyrmion transport. In the absence of Gilbert damping and applied current, the curvature-induced force drives position-dependent azimuthal precession along the nanotube surface. Under applied spin-polarized currents, we identify a critical current $u_\mathrm{c}$ below which the skyrmion becomes axially pinned while undergoing steady azimuthal rotation, whereas above $u_\mathrm{c}$ it propagates along the nanotube along distinct oscillatory trajectories shaped by the modulation profile. Thus, MNTs provide a versatile platform to harness curvature gradients for engineering pinning potentials, controlling propagation trajectories, and guiding skyrmionic motion in three-dimensional curved architectures.

\section{Theoretical model}

\begin{figure}
    \centering
\includegraphics[width=0.90\linewidth]{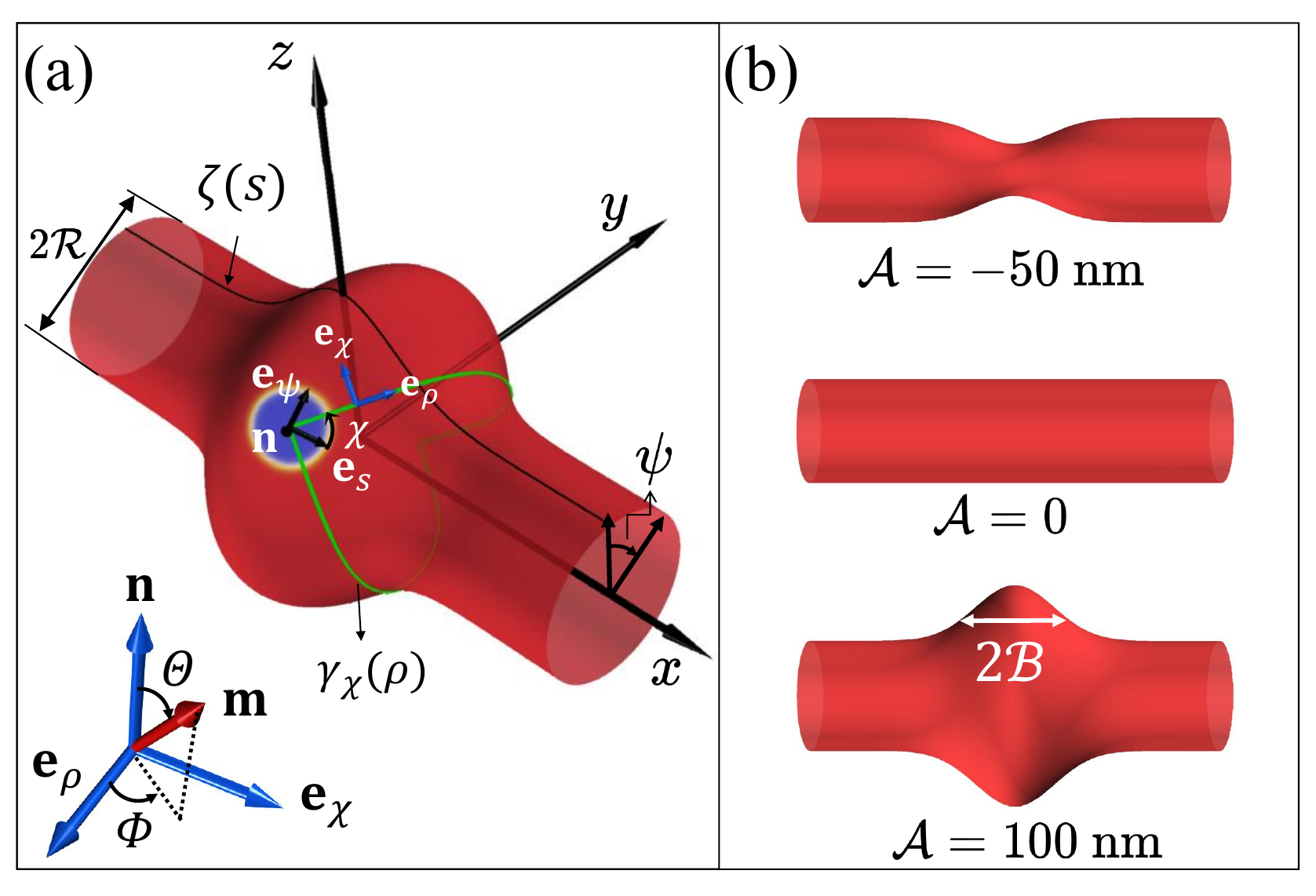}
    \caption{ Geometry of a modulated nanotube with $\mathcal{A} = \mathcal{B} = \mathcal{R} = 100\,\mathrm{nm}$, where the surface is parameterized by the arc-length coordinate $s$ and the azimuthal angle $\psi$. (b) Modulated nanotube profiles for three representative values of $\mathcal{A}$, holding $\mathcal{B} = \mathcal{R} = 100\,\mathrm{nm}$ fixed.}
    \label{fig:geo}
\end{figure}

In our model, we consider a MNT with a non-uniform radius [See Fig.~\ref{fig:geo}(a)] and thin shell thickness $\ell\ll \mathcal{R}$, with $\mathcal{R}$ being the MNT characteristic radius. We parameterize this MNT by a revolution surface of a Gaussian profile curve $\boldsymbol{\zeta}(x) = x\,\hat{\mathbf{x}} + z(x)\,\hat{\mathbf{z}}$, where $z(x) = \mathcal{R} + \mathcal{A}e^{-(x/\mathcal{B})^2}$. Here, $\mathcal{A}$ is the maximum height of the Gaussian surface, and $\mathcal{B}$ represents the characteristic length of the Gaussian. By varying $\mathcal{A}$, one obtains three different types of MNTs. Specifically, $\mathcal{A} < 0$ corresponds to a constricted MNT (CN), $\mathcal{A} = 0$ to a uniform MNT (UN), and $\mathcal{A} > 0$ to a bulged MNT (BN). The arc length associated with this curve is given by $s(x) = \int_{x_0}^{x} \sqrt{1 + z'(x')^2}\,\mathrm{d}x'$, which allows us to reformulate both $x$ and $z(x)$ in terms of $s$. This profile $\boldsymbol{\zeta}(s)$ is then extended into a two-dimensional surface of revolution by rotating it about the $x$-axis and introducing the azimuthal angle $\psi \in [-\pi,\pi]$, resulting in a surface $\boldsymbol{\sigma}(s,\psi)$ depicted in Fig.~\ref{fig:geo}, parametrized as

\begin{equation}
	\boldsymbol{\sigma}(s,\psi) = x(s)\,\vec{\hat{x}} 
	+ z(s)\,[\sin\psi\,\vec{\hat{y}} + \cos\psi\,\vec{\hat{z}}].
	\label{w1_eq}
\end{equation}

The resulting surface generates orthogonal tangent vectors $\boldsymbol{g}_\mu = \partial\boldsymbol{\sigma}/\partial\mu$, where $\mu \in \{s,\psi\}$. We define the local orthonormal basis $\{\mathbf{e}_s, \mathbf{e}_\psi, \mathbf{n}\}$, where $\mathbf{e}_s = \boldsymbol{g}_s/\vert{}\boldsymbol{g}_s\vert{}$ and $\mathbf{e}_\psi = \boldsymbol{g}_\psi/\vert{}\boldsymbol{g}_\psi\vert{}$ are the unit tangent vectors along the arc-length and azimuthal directions, respectively, while $\mathbf{n} = \mathbf{e}_s \times \mathbf{e}_\psi$ is the unit normal vector. The geometry of the surface is characterized by the metric tensor $g_{\mu\nu} = \boldsymbol{g}_\mu \cdot \boldsymbol{g}_\nu$ and the shape operator components $h_{\mu\nu} = \mathbf{n} \cdot \nabla_\mu \mathbf{e}_\nu$, with $\nabla_\mu = g_{\mu\mu}^{-1/2}\partial_\mu$. For the surface of revolution described by Eq.~\eqref{w1_eq}, the metric tensor and the shape operator in the orthonormal basis take the diagonal forms $[g_{\mu\nu}] = \mathrm{diag}\left(1, z^2\right)$ and $[h_{\mu\nu}] = \mathrm{diag}(\kappa_1, \kappa_2)$, respectively, where the principal curvatures are given by $\kappa_1 = x'z'' - z'x''$ and $\kappa_2 = -x'/z$, with primes denoting derivatives with respect to $s$. Therefore, the MNT is characterized by the mean curvature $\mathscr{H} =\kappa_1+\kappa_2= x'z'' - z'x'' - x'/z$.

Our study focuses on skyrmion transport along MNTs. Because Bloch skyrmions exhibit a weaker response to surface curvature than their Néel counterparts~\cite{Yershov-SkDrift}, we consider an MNT with interfacial DMI, which stabilizes Néel skyrmions.
To represent a skyrmionic profile hosted on the MNT surface, one can use geodesic polar coordinates (GPC) \cite{costilla,Tristan21,Carmo16}. In this framework, the skyrmion texture is expressed in the local basis $\{\mathbf{e}_\rho, \mathbf{e}_\chi, \mathbf{n}\}$ as $\mathbf{m} = \sin\Theta(\rho)\left[\cos\Phi_0\mathbf{e}_\rho + \sin\Phi_0\mathbf{e}_\chi\right] + \cos\Theta(\rho)\mathbf{n}$, where $\Phi_0$ is a constant phase angle determining the skyrmion helicity and $\Theta(\rho)$ represents the skyrmion profile of a planar film.
It is represented along the arc length $\rho$ of the geodesic $\boldsymbol{\gamma}_{\chi}(\rho)$, launched from the skyrmion center $(X^1,X^2)$ at an angle $\chi$ relative to the principal direction $\mathbf{e}_s$. As illustrated in Fig.~\ref{fig:geo}(a), the unit tangent vector to the geodesic is defined as $\mathbf{e}_{\rho} = \partial_{\rho}\boldsymbol{\gamma}_{\chi}$, the orthogonal tangent vector is $\mathbf{e}_{\chi} = \mathbf{n} \times \mathbf{e}_{\rho}$.

In our model, we consider three main contributions to the total magnetic energy: isotropic exchange, interfacial DMI, and effective magnetic anisotropy, which also accounts for the dipolar contribution since, in the thin-shell limit, the magnetostatic interaction can be approximated as an easy-surface shape anisotropy with constant $K_d = \mu_0 M_s^2 / 2$. The total energy $\mathcal{H}$ is therefore written as

\begin{equation}
\label{eq: TotalE}
\mathcal{H}=\ell\,\int(\mathscr{E}_\text{ex} + \mathscr{E}_{\text{DM}} + \mathscr{E}_\text{an})\dd^2\vec{r}\,,
\end{equation}

\noindent
where $\mathscr{E}_{\mathrm{ex}} = A\,(\nabla\mathbf{m})^2$, $\mathscr{E}_{\mathrm{DM}} = \mathcal{D}\,[m_n(\nabla\cdot\mathbf{m}) - (\mathbf{m}\cdot\nabla)m_n]$, and $\mathscr{E}_{\mathrm{an}} = K\,(1 - m_n^2)$ are the exchange, DMI, and anisotropy energy densities, respectively. Here, $m_n$ is the magnetization component along the surface normal, while $A$, $\mathcal{D}$, and $K=K_a-K_d$ denote the exchange stiffness, interfacial DMI constant, and effective anisotropy, respectively. The latter combines the intrinsic magnetocrystalline anisotropy constant $K_a$ and $K_d$.

Within the GPC framework, assuming the skyrmion is far from the MNT ends, the total skyrmion energy can be written as~\cite{costilla}
\begin{equation}
\label{eq:Htot-Xi}
\begin{aligned}
\mathcal{H}
&= E_0
-8\pi {\ell}
\left(
\cos\Phi_0 A\,\mathcal{C}_1
-
\mathcal{D}\,\mathcal{C}_2
\right)
\mathscr{H}(X^1,X^2)
\\
&\quad+
\mathcal{O}\left(
\kappa_1^2,\kappa_2^2,\kappa_1\kappa_2
\right),
\end{aligned}
\end{equation}

\noindent where $\Phi_0 = 0\, (\pi)$ for a Néel skyrmion, $E_0$ is the energy of the skyrmion in a planar film, and the coefficients $\mathcal{C}_n$ are given by

\begin{equation}\label{eq:Cn}
\begin{aligned}
    \mathcal{C}_0 &=\frac{1}{4}\int\limits_0^\infty\dd\rho\rho \left[\Theta'^2+\frac{\sin^2\Theta}{\rho^2}\right],\\
    \mathcal{C}_1 &=\frac14\int\limits_0^\infty\dd\rho\rho\left[\Theta'+\frac{\sin\Theta\cos\Theta}{\rho}\right], &\\\mathcal{C}_2&=\frac14\int\limits_0^\infty\dd\rho\rho\sin^2\Theta.
\end{aligned}    
\end{equation}

To analyze skyrmion motion along the MNT, we model the ferromagnet using the Landau–Lifshitz–Gilbert (LLG) equation including the Zhang–Li spin-transfer torques \cite{Zhang04}.

\begin{equation}\label{eq:LL-ZhLi}
		\frac{\partial \vec{m}}{\partial t}=\frac{\gamma}{M_s}\vec{m}\times\frac{\delta \mathcal{H}}{\delta\vec{m}}+\alpha\vec{m}\times\frac{\partial\vec{m}}{\partial t} +\boldsymbol{\tau}_{\text{stt}},
\end{equation}

\noindent 
where $\gamma > 0$ denotes the electron gyromagnetic ratio, $\vec{m} = \vec{M}/M_s$ is the normalized magnetization vector, $M_s$ is the saturation magnetization, and $\alpha$ is the Gilbert damping constant. The spin-transfer torque is given by

\begin{equation}\label{eq:ZhLi-STT}
\boldsymbol{\tau}_{\text{stt}} =\vec{m}\times\left[\vec{m}\times(\vec{u}\cdot\vec{\nabla})\vec{m}\right]+\beta \left[\vec{m}\times(\vec{u}\cdot\vec{\nabla})\vec{m}\right].
\end{equation}

\noindent
Here, $\beta$ is the non-adiabaticity parameter, and $\mathbf{u} = -\mathbf{j} P \mu_\mathrm{B} / (\vert{}e\vert{} M_\mathrm{s})$ has dimensions of velocity and is proportional to the current density $\mathbf{j}$, where $P$ is the spin polarization, $\mu_\mathrm{B}$ is the Bohr magneton, and $e$ is the electron charge.

The dynamics of a magnetic texture on a curved surface $\boldsymbol{\sigma}(\xi^1,\xi^2)$, parameterized by curvilinear coordinates $(\xi^1,\xi^2)$, are governed by the generalized Thiele equation for curved systems~\cite{costilla}. This equation is derived from the magnetization dynamics equation~\eqref{eq:LL-ZhLi} using a traveling-wave Ansatz $\mathbf{m}=\mathrm{m}^\mu(\xi^1-X^1,\xi^2-X^2)\mathbf{e}_\mu+\mathrm{m}_n(\xi^1-X^1,\xi^2-X^2)\mathbf{n}$ with time-dependent collective coordinates $X^\mu(t)$. Within the geodesic polar coordinates (GPC) framework, the resulting equation takes the form~\cite{costilla}

\begin{equation}\label{eq:Thiele-main}
   G_{\mu\nu}(V^\nu-u^\nu)=-F_\mu+D_{\mu\nu}(\alpha V^\nu-\beta u^\nu)+(G^u_{\mu\nu}-\beta D^u_{\mu\nu})u^\nu,
\end{equation}

\noindent
where $V^\mu = \sqrt{g_{\mu\mu}(X^1,X^2)}\,\dot{X}^\mu$ [$\mu=(1,2)$] are the skyrmion velocity components along the curved surface, and

\begin{equation}
\label{eq:force}
F_\mu=-\frac{1}{\sqrt{g_{\mu\mu}(X^1,X^2)}}\frac{\partial\mathcal{H}}{\partial X^\mu}
\end{equation}

\noindent
is the effective force acting on the skyrmion. Here, $G_{\mu\nu}$ and $D_{\mu\nu}$ denote the components of the gyrotensor and damping tensor, respectively. The current-curvature-induced gyrotensor (CCG), $G^\mathrm{u}_{{\mu\nu}} = \mathcal{G}^\mathrm{u}_{\mu\nu}/\sqrt{g_{\mu\mu}(X^1,X^2)}$, and the current-curvature-induced dissipative dyadic (CCD), $D^\mathrm{u}_{{\mu\nu}} = \mathcal{D}^\mathrm{u}_{\mu\nu}/\sqrt{g_{\mu\mu}(X^1,X^2)}$, represent geometric contributions to the generalized Thiele equation for flat geometries \cite{Thiaville05}, and are defined as~\cite{costilla}

    \begin{eqnarray}\label{eq:coefs-Thiele}
\mathcal{G}_{\mu\nu}^u =& \ell\frac{M_s}{\gamma}\int&\begin{vmatrix}
            \mathrm{m}^1 & \partial_\mu\mathrm{m}^1 & \Omega_\nu \mathrm{m}^2 -h_{1\nu}\mathrm{m}_n \\
            \mathrm{m}^2 & \partial_\mu\mathrm{m}^2 & -\Omega_\nu \mathrm{m}^1 -h_{2\nu}\mathrm{m}_n \\
            \mathrm{m}_n & \partial_\mu\mathrm{m}_n & h_{\nu\gamma}\mathrm{m}^\gamma
        \end{vmatrix}\dd S\,,\nonumber\\\nonumber\\
       \mathcal{D}^\mathrm{u}_{\mu\nu}=& \ell\frac{M_s}{\gamma}\int&\left[\partial_\mu\mathrm{m}^\gamma(\Omega_\nu\epsilon_{\gamma\delta}\mathrm{m}^\delta-h_{\nu\gamma}\mathrm{m}_n)\right.\nonumber\\& &+\left. \partial_\mu \mathrm{m}_n h_{\nu\gamma}\mathrm{m}^\gamma
         \right]\dd S\,,
\end{eqnarray}

\noindent
where $\dd S = \sqrt{\vert{}g\vert{}}\,\dd\xi^1\dd\xi^2$ is the surface area element, $g = \det(g_{\mu\nu})$ is the determinant of the metric tensor, and $\Omega_\alpha = \mathbf{e}_s \cdot \nabla_\alpha \mathbf{e}_\psi$ is the modified spin connection~\cite{Gaididei-PRL}.

\section{Static properties of skyrmions on MNTs}  

Using Eq.~\eqref{eq:Htot-Xi}, we obtain the position-dependent relative energy of a Néel skyrmion with $\Phi_0 = 0$, defined as $\Delta E = \mathcal{H}(X^1) - E_0$. We consider the three representative geometries shown in Fig.~\ref{fig:geo}(b): a CN with $\mathcal{A} = -50\,\mathrm{nm}$, a BN with $\mathcal{A} = 100\,\mathrm{nm}$, and a UN with $\mathcal{A} = 0\,\mathrm{nm}$. In all cases, the NT thickness is $\ell = 1.5\,\mathrm{nm}$ and its radius is $\mathcal{R} = 100\,\mathrm{nm}$. The material parameters correspond to a Pt/Co/AlO$_x$ layer stack \cite{Kravchuk2018}, with $M_\mathrm{s} = 1.1 \times 10^{6}\,\mathrm{A/m}$, $A = 1.6 \times 10^{-11}\,\mathrm{J/m}$, $K = 5.8 \times 10^5\,\mathrm{J/m}^3$, and $\mathcal{D} = 2.8\,\mathrm{mJ/m}^2$. Note that the case $\mathcal{D} > 0$ and $\Phi_0 = 0$ corresponds to a skyrmion with boundary conditions $\Theta(0) = \pi$ and $\Theta(\infty) = 0$; that is, the skyrmion core is magnetized radially inward, whereas the ground state far from the skyrmion center is magnetized outward.

\begin{figure}
    \centering
    \includegraphics[width=0.9\linewidth]{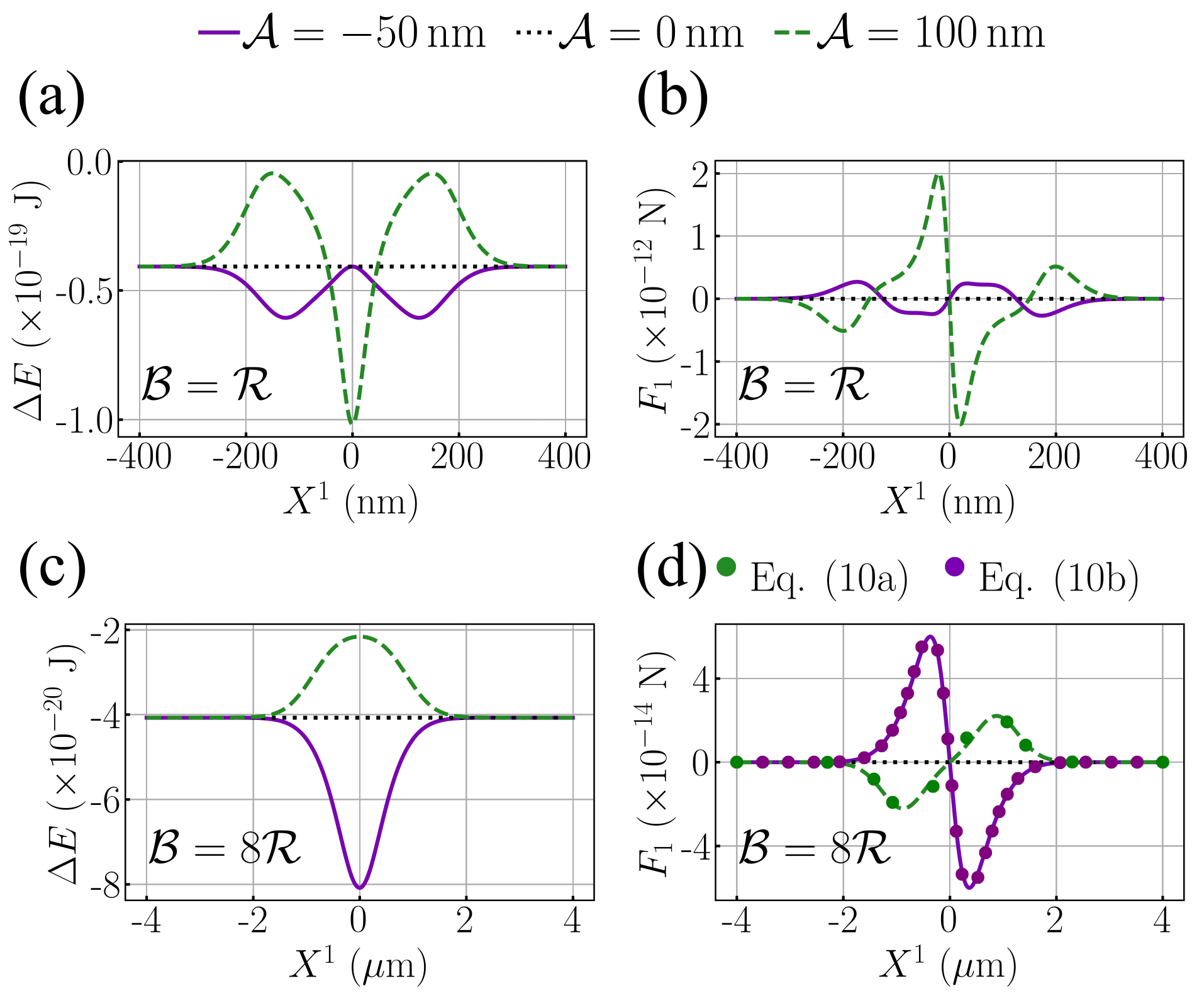}
 \caption{ (a) Néel skyrmion relative energy $\Delta E$ along $X^1$ in a CN ($\mathcal{A} = -50\,\mathrm{nm}$, solid purple), UN ($\mathcal{A} = 0\,\mathrm{nm}$, dotted black), and BN ($\mathcal{A} = 100\,\mathrm{nm}$, dashed green) for $\mathcal{B} = \mathcal{R} = 100\,\mathrm{nm}$. (b) Curvature-induced force $F_1$. Curves represent numerical results while symbols represent the analytical approximation for $F_1$, given by Eq.~\eqref{eq:F1-approx}.} 
\label{fig:Energy_Inv}
\end{figure}

Figure~\ref{fig:Energy_Inv} reveals distinct behaviors for the skyrmion relative energy as a function of the Gaussian characteristic length $\mathcal{B}$. For small values of $\mathcal{B}$ (e.g., $\mathcal{B} = \mathcal{R}$, shown as the green-dashed line in Fig.~\ref{fig:Energy_Inv}(a)), $\Delta E$ forms a symmetric potential well with a minimum at $X^1 = 0$, bounded by two energy barriers located symmetrically at $X^1 \approx \pm 150\,\mathrm{nm}$. This minimum defines a stable equilibrium position for the skyrmion at the center of the BN. Conversely, for the CN system (purple line), two global energy minima appear at $X^1 \approx \pm 125\,\mathrm{nm}$, representing the most stable skyrmion positions, whereas $X^1 = 0$ corresponds to a global energy maximum. As expected, a skyrmion hosted in a UN (dotted black line) has an energy that is independent of its position along the MNT \cite{Wang2019,Wang-PRB-2023,Huo_2019}.

The energy gradient of the Néel skyrmion in the BN and CN systems can be associated with a curvature-induced effective force (CIF) $F_1$ acting along the $\mathbf{e}_s$ direction. Since $g_{11} = 1$, Eq.~\eqref{eq:force} reduces to a general expression for the CIF in an MNT, given by $F_1 = \Xi\left[ x'z''' - z'x''' - z^{-1}(x'' - x'z'z^{-1}) \right]$, where $\Xi = 8\pi \ell \left( A\mathcal{C}_1 - \mathcal{D}\,\mathcal{C}_2 \right)$. Figure~\ref{fig:Energy_Inv}(b) illustrates the numerical calculation of $F_1$ for the CN and BN geometries, represented by the solid purple and dashed green lines, respectively. In the BN geometry, the Néel skyrmion experiences its strongest force near $X^1 = -20\,\mathrm{nm}$, acting along $+\mathbf{e}_s$, whereas near $X^1 = 20\,\mathrm{nm}$ the force reverses direction and acts along $-\mathbf{e}_s$. These positions correspond to the MNT regions where the energy gradient reaches its maximum, which is directly associated with the mean curvature gradient~\cite{Korniienko2020}. Thus, a skyrmion in the BN system experiences an attractive CIF that draws it toward the Gaussian center. Conversely, the CN geometry induces a repulsive CIF near the center, tending to trap the skyrmion at two symmetric equilibrium positions on opposite sides of the Gaussian center. These geometry-induced effects invert for larger values of $\mathcal{B}$. As shown in Fig.~\ref{fig:Energy_Inv}(c) for $\mathcal{B} = 8\mathcal{R}$, the energy profile $\Delta E$ in the BN geometry inverts, exhibiting a maximum at $X^1 = 0$. Similarly, the maximum at $X^1 = 0$ observed in the CN geometry for $\mathcal{B} = \mathcal{R}$ becomes a minimum for $\mathcal{B} = 8\mathcal{R}$.

The geometry-induced changes in the extrema of $\Delta E$ depend on the interplay between $\mathcal{A}$, $\mathcal{B}$, and $\mathcal{R}$. Consequently, a transition from a local maximum to a local minimum when $X^1 = 0$ 
occurs at a critical Gaussian width $\mathcal{B}_c$, determined by the condition $\Delta E''(0) = 0$. In particular, this condition yields $\mathcal{B}_c^{\textsc{bn}} = \mathcal{R}\sqrt{2(7 + \sqrt{61})}$ for the BN geometry (with $\mathcal{A} = \mathcal{R}$) and $\mathcal{B}_c^{\textsc{cn}} = \mathcal{R}\sqrt{6}/2$ for the CN geometry (with $\mathcal{A} = -\mathcal{R}/2$). In the limit $|\mathcal{A}| \ll \mathcal{R}$, the critical width $\mathcal{B}_c \approx \sqrt{6}\mathcal{R}$ is independent of $\mathcal{A}$. Although a general analytical expression for $\mathcal{B}_c$ valid across arbitrary parameter values can be derived, it is cumbersome and is therefore presented in Appendix~\ref{AppPseudo} alongside Fig.~\ref{fig:Bc}, which summarizes the main results and illustrates the inversion of the energy extrema. For the BN geometry with $\mathcal{A} = \mathcal{R} = 100\,\mathrm{nm}$, the critical value is $\mathcal{B}_c^{\textsc{bn}} \approx 544.3\,\mathrm{nm}$. 

This transition is also reflected in the force component $F_1$ [Fig.~\ref{fig:Energy_Inv}(d)], signaling an inversion between the attractive and repulsive regimes at the center of the MNT. Consequently, the Gaussian characteristic length $\mathcal{B}$ serves as a control parameter for skyrmion stabilization at the MNT center. Although the exact expressions for the force in both BN and CN geometries are cumbersome and require numerical evaluation, approximate analytical results can be derived in the limit $\mathcal{B} \gg (|\mathcal{A}|,\mathcal{R})$, yielding

\begin{equation}\label{eq:F1-approx}
    F_1\approx\Xi \frac{z'}{z^2}\approx-\Xi\frac{2\mathcal{A}X^1e^{-(X^1/\mathcal{B})^2}}{\mathcal{B}^2\left[\mathcal{R}+\mathcal{A}e^{-(X^1/\mathcal{B})^2}\right]^2}
\end{equation}



\noindent 
These asymptotic results are represented by the purple (BN) and green (CN) dots in Fig.~\ref{fig:Energy_Inv}(d), demonstrating excellent agreement between the analytical approximation and the numerical calculations.

The attractive or repulsive character of the skyrmion potential has also been shown to be controllable through local modifications of the magnetic properties, such as the perpendicular magnetic anisotropy (PMA) \cite{Lin2022,deAssis2023} and the DMI \cite{Gorsh2022}, as well as through geometrical modifications, such as local thickness modulations that induce pinning potentials \cite{Pathk2021,Purnama2015}. Here, we show that the attractive or repulsive nature of the skyrmion potential can be controlled by varying the Gaussian characteristic length $\mathcal{B}$ of the MNT geometry, without modifying the magnetic material parameters.

\section{Skyrmion motion on MNTs}

The equations of motion for a Néel skyrmion in a modulated nanotube are obtained by calculating all tensors appearing in Eq.~\eqref{eq:Thiele-main} to linear order in the principal curvatures within the GPC framework~\cite{costilla}. The gyrovector and damping tensors retain the same form as in a planar film, $G_{\mu\nu} = G\epsilon_{\mu\nu}$ and $D_{\mu\nu} = D\delta_{\mu\nu}$, where $G = 4\pi N_{\mathrm{top}}\,\ell\,M_\mathrm{s}/\gamma$ and $D = 4\pi h\,M_\mathrm{s}\mathcal{C}_0/\gamma$. Here, $\epsilon_{\mu\nu}$ and $\delta_{\mu\nu}$ are, respectively, the two-dimensional Levi-Civita antisymmetric tensor and the Kronecker delta, while $N_{\mathrm{top}} = \left[\cos\Theta(0) - \cos\Theta(\infty)\right]/2$ represents the skyrmion topological charge. For the Néel skyrmion, the CCG and CCD tensors in the modulated nanotube reduce to $G_{\mu\nu}^\mathrm{u} = 0$ and $D_{\mu\nu}^\mathrm{u} = -4\pi h\,M_\mathrm{s}\mathcal{C}_1 h_{\mu\nu}/\gamma$. Since an MNT has a small thickness $\ell$, its cross-sectional area varies along the tube radius following the $\mathbf{e}_s$ direction. Consequently, the applied current density depends on the position along the MNT. To account for this effect, we consider the following spatially dependent current density  $u^1 = \mathscr{U}^{1}
{\mathcal{R}}\left[
	{\mathcal{R} + \mathcal{A}e^{-\left(\frac{{X}^1}{\mathcal{B}}\right)^2}}\right]^{-1}$, which corresponds to a constant total current. Here, $\mathscr{U}^{1}$ denotes the corresponding current density for a nanotube with a constant radius $\mathcal{R}$. Considering a current injected along the arc-length direction $\mathbf{e}_s$, such that $\mathbf{u} = u^1\mathbf{e}_s$, Eq.~\eqref{eq:Thiele-main} yields the following system of coupled differential equations~\cite{costilla}

\begin{subequations}\label{Thiele-Costilla}
\label{eq:diff}
	\begin{align}
		&\dot{X}^1= [G\Lambda_G + \alpha\,\beta\,\Lambda_D(D + D_{11}^u)] u^1 + \alpha \Lambda_DF_1\,,\\
		&	\dot{X}^2=  g_{22}^{-1/2} \Lambda_G \{-F_1 + [ (\alpha - \beta )D -\beta D_{11}^{u}]u^1\}\,,
	\end{align}
\end{subequations}

\noindent
where $\Lambda_G= G/(G^2 + \alpha^2 D^2  )$ and $\Lambda_D= D/(G^2 + \alpha^2 D^2)$.

\subsection{Curvature-induced azimuthal motion}

To contextualize curvature-driven skyrmion transport along the nanotube, we recall that curvature gradients induce spontaneous skyrmion motion around localized surface deformations, such as Gaussian bumps~\cite{Korniienko2020}, toroidal surfaces~\cite{costilla}, or spiral structures \cite{Yershov2022,Chen_2026}. In the absence of Gilbert damping ($\alpha = 0$) and external applied currents, $u^1 = 0$, Eq.~\eqref{eq:diff} reduces to $\dot{X}^1 = 0$ and $\dot{X}^2 = -\Lambda_G g_{22}^{-1/2}F_1 $, indicating that the skyrmion remains stationary along the $\mathbf{e}_s$ direction whereas it exhibits azimuthal motion along the $\mathbf{e}_\psi$ direction, provided that $F_1 \neq 0$. 

\begin{figure}
    \centering
\includegraphics[width=0.9\linewidth]{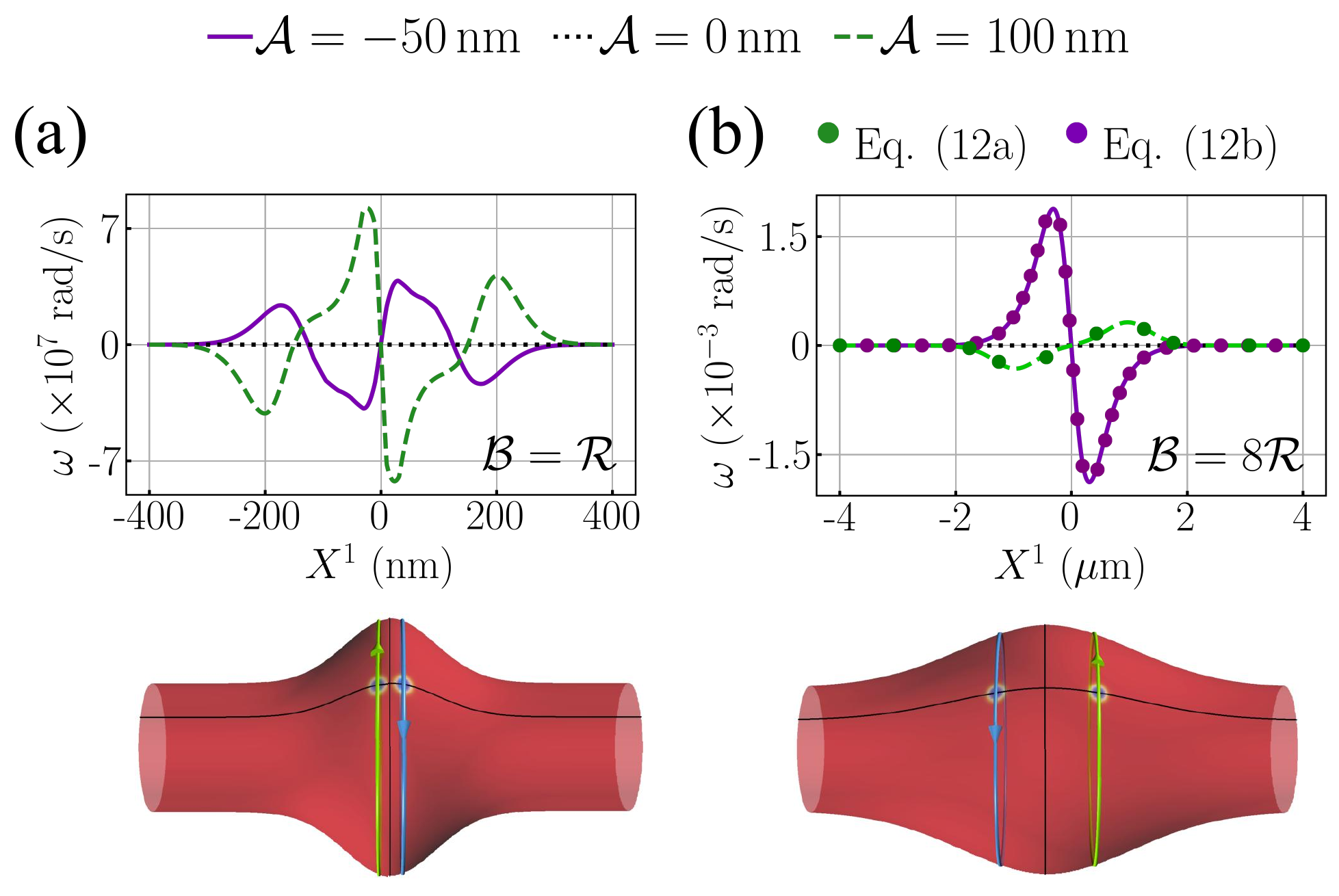}
    \caption{Rotational frequency of the Néel skyrmion as a function of its position in a constricted (purple), uniform (black-dotted), and bulged (green-dashed) NT with $\mathcal{R}=100$ nm and (a) $\mathcal{B}=\mathcal{R}$ and (b) $\mathcal{B}=8\mathcal{R}$. Dots depict the rotational frequency from Eq. \eqref{eq:omega-approx}. Bottom panels show a schematic representation of the azimuthal precession orbits of the skyrmion on the BN. A clockwise rotation is presented in blue, while a counterclockwise rotation is shown in green.}
    \label{fig:Freq}
\end{figure}

Identifying this azimuthal time derivative $\dot{X}^2$ as the angular rotation rate, the curvature-gradient-induced angular velocity $\omega$ of the skyrmion in the MNT takes the explicit form $\omega = -\Lambda_G g_{22}^{-1/2} F_1$. Because $F_1$ depends on $X^1$, both the magnitude and sign of the induced rotation are governed by the local curvature profile at that position along the MNT. The upper panels of Fig.~\ref{fig:Freq} show the angular velocity as a function of $X^1$ for (a) $\mathcal{B} = \mathcal{R}$ and (b) $\mathcal{B} = 8\mathcal{R}$, where green-dashed, solid purple, and black-dotted curves correspond to $\mathcal{A} = 100\,\mathrm{nm}$, $\mathcal{A} = -50\,\mathrm{nm}$, and $\mathcal{A} = 0\,\mathrm{nm}$, respectively. For $\mathcal{B} = \mathcal{R}$, the angular velocity of a skyrmion on the BN reaches $\omega \approx \pm 8.2 \times 10^{7}\,\mathrm{rad/s}$ at $X^1 \approx \pm 23.8\,\mathrm{nm}$, corresponding to a maximum revolution frequency $f = \lvert\omega\rvert / 2\pi \approx 13.1\,\mathrm{MHz}$. By contrast, for the CN, the maximum frequency is approximately $6.1\,\mathrm{MHz}$ at $X^1 \approx \pm 29.4\,\mathrm{nm}$, with rotation along the $\pm\mathbf{e}_\psi$ directions. The main effect of increasing $\mathcal{B}$ is a reversal in the sense of the position-dependent skyrmion rotation, as seen in Fig.~\ref{fig:Freq}(b), which occurs once the characteristic length of the Gaussian profile exceeds a critical value $\mathcal{B}_c$. Furthermore, the rotation frequency decreases as the curvature-induced force weakens at larger $\mathcal{B}/\mathcal{A}$ ratios.

From Eq.~\eqref{eq:F1-approx}, we can obtain analytical expressions for the angular velocity of a Néel skyrmion in the BN and CN systems in the limit $\mathcal{B}\gg (|\mathcal{A}|,\mathcal{R})$, given by

\begin{equation}\label{eq:omega-approx}
    \omega\approx\frac{2\,\Xi\,\Lambda_G\,\mathcal{A}\,X^1e^{-(X^1/\mathcal{B})^2}}{\mathcal{B}^2\left[\mathcal{R}+\mathcal{A}e^{-(X^1/\mathcal{B})^2}\right]^3}\,.
\end{equation}


\noindent
Analytical results obtained from these expressions for a BN ($\mathcal{A} = \mathcal{R} = 100\,\mathrm{nm}$) and a CN ($\mathcal{A} = -\mathcal{R}/2 = -50\,\mathrm{nm}$) are represented by green and purple dots in Fig.~\ref{fig:Freq}(b), respectively, showing good agreement with the numerical results, represented by lines.

\subsection{Current-driven transport}

\begin{figure}
    \centering
    \includegraphics[width=0.90\linewidth]{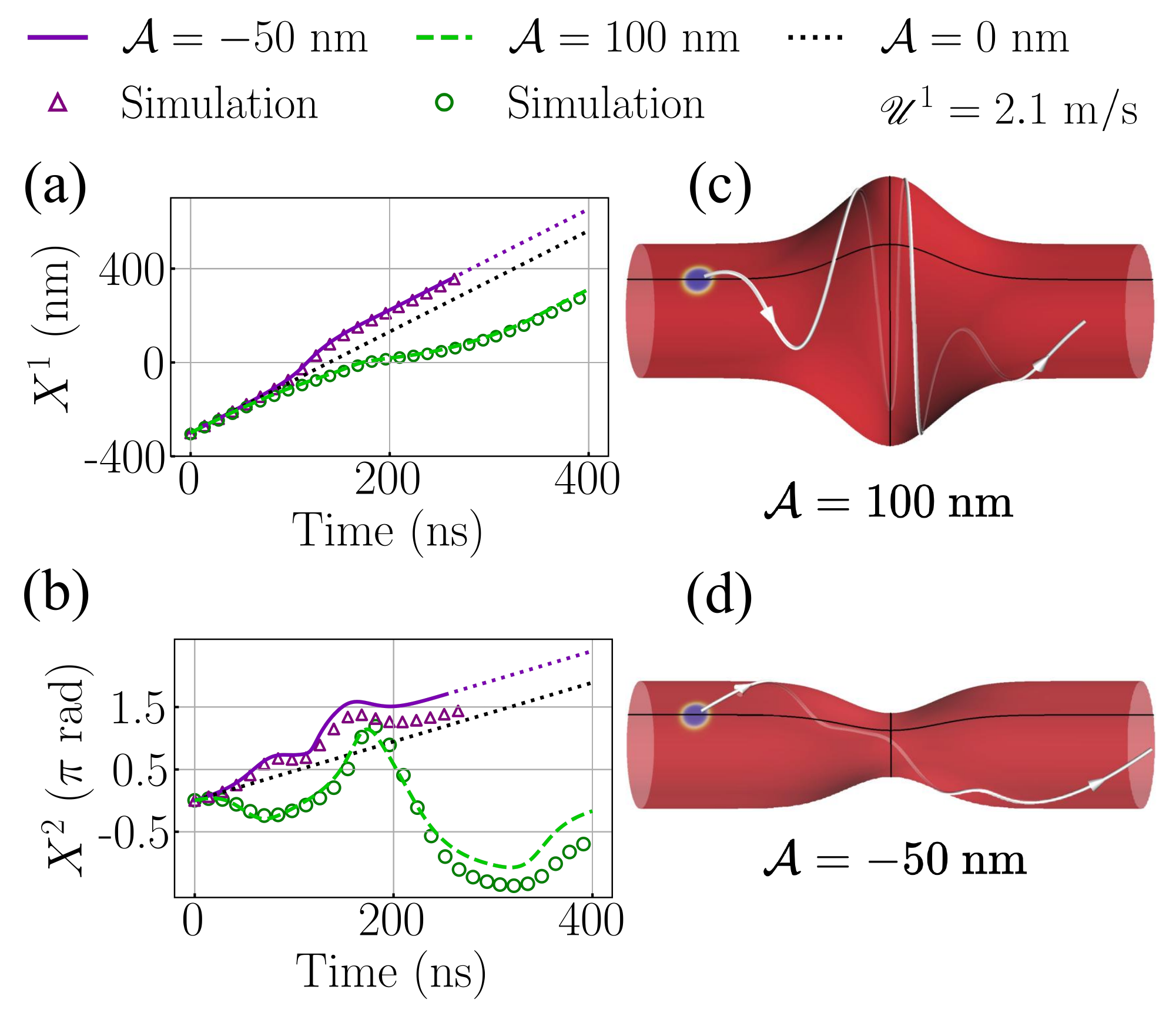}
    \caption{ Current-driven dynamics of the Néel skyrmion on the MNT for $\mathcal{B}
=\mathcal{R}=100$ nm, $\mathscr{U}^1 = 2.1~\mathrm{m/s}$, $\alpha = 0.02$, and $\beta = 0.5$. (a) Arc-length position $X^1(t)$ and (b) azimuthal position $X^2(t)$ of the Néel skyrmion in the MNT, obtained as solutions of Eqs.~\eqref{Thiele-Costilla}, and symbols denote the micromagnetic simulation results, showing the trajectories for (c) the BN and (d) the CN.}
    \label{fig:dynamics1}
\end{figure}

We now analyze skyrmion motion under different applied current densities. To drive the skyrmion along the arc-length direction $\mathbf{e}_s$, we apply a spin-polarized current corresponding to $\mathscr{U}^1 = 2.1\,\mathrm{m/s}$, using a spin polarization $P = 0.5$, Gilbert damping parameter $\alpha = 0.02$, and non-adiabaticity parameter $\beta = 0.5$. The skyrmion trajectory $(X^1, X^2)$ is obtained by numerically solving Eq.~\eqref{eq:diff}. As shown in Fig.~\ref{fig:dynamics1}(a), the longitudinal position
$X^1$ of the Néel skyrmion increases almost linearly with time, regardless of the value of $\mathcal{A}$. In contrast, for $\mathcal{A} \neq 0$, the azimuthal coordinate $X^2$ exhibits a nonlinear time dependence, as depicted in Fig.~\ref{fig:dynamics1}(b). Consequently, subtle variations in skyrmion propagation along the MNT that are barely discernible in $X^1$ become clearly evident in the azimuthal evolution $X^2$.

The skyrmion exhibits distinct dynamical behaviors as it propagates along the BN, CN, and UN structures. For the BN, during the first $70\,\mathrm{ns}$, the azimuthal velocity component $V^2$ points along $-\mathbf{e}_\psi$. This initial reversal of the azimuthal motion arises from the curvature-induced force $F_1$, which modifies the transverse gyrotropic response of the skyrmion. As $F_1$ changes sign along the nanotube, its contribution to the transverse velocity also varies, reversing the azimuthal motion. The position-dependent sign of $V^2$ produces a pronounced back-and-forth motion associated with skyrmion drift~\cite{Yershov2022}, resulting in an oscillatory trajectory around the initial azimuthal position $X^2 = 0$, as shown in Fig.~\ref{fig:dynamics1}(c). For the CN, during the first $70\,\mathrm{ns}$, the skyrmion moves along $+\mathbf{e}_\psi$ owing to the positive curvature-induced force over this interval. The azimuthal velocity $V^2$ subsequently reverses as the balance between the curvature-induced force and the gyrotropic contribution changes sign, yielding oscillatory azimuthal motion [Fig.~\ref{fig:dynamics1}(b)]. Notably, unlike in the BN, the skyrmion does not return to $X^2 = 0$; instead, the accumulated azimuthal displacement remains positive, producing an oscillatory trajectory confined to the $X^2 > 0$ region, as depicted in Fig.~\ref{fig:dynamics1}(d).

To validate our theoretical results, we have performed micromagnetic simulations using the finite-element solver \textsc{SpinFEMx}~\cite{FenicsxMicromagnetics}, built on the FEniCSx finite-element framework~\cite{fenicsxpackage}. The MNTs, with a wall thickness of $\ell = 1.5\,\mathrm{nm}$, are discretized using \textsc{Gmsh}~\cite{Geuzaine2009} into tetrahedral meshes with an average element size of approximately $1.5\,\mathrm{nm}$, smaller than the exchange length $l_\mathrm{ex} = \sqrt{A/K} \approx 5.2\,\mathrm{nm}$. The resulting meshes contain on the order of $4.6 \times 10^6$ elements for the BN geometry and approximately $3.1 \times 10^6$ elements for the CN geometry. A N\'{e}el skyrmion was nucleated by initializing a cylindrical region of radius $15\,\mathrm{nm}$ in the $z > 0$ region, with the magnetic moments oriented opposite to the local surface normal, $\mathbf{m} = -\mathbf{n}$. The system was subsequently relaxed for $50\,\mathrm{ns}$ with precessional dynamics disabled to reach a metastable equilibrium configuration with a skyrmion radius of approximately $7.5\,\mathrm{nm}$ centered at $(X^1, X^2) = (-300\,\mathrm{nm}, 0\,\mathrm{nm})$. Results from simulation are plotted as discrete symbols in Figs.~\ref{fig:dynamics1}(a) and~\ref{fig:dynamics1}(b) (purple triangles for CN and green circles for BN), demonstrating good agreement with the analytical model.

\subsection{Pinned regime}

\begin{figure}
    \centering
    \includegraphics[width=0.90\linewidth]{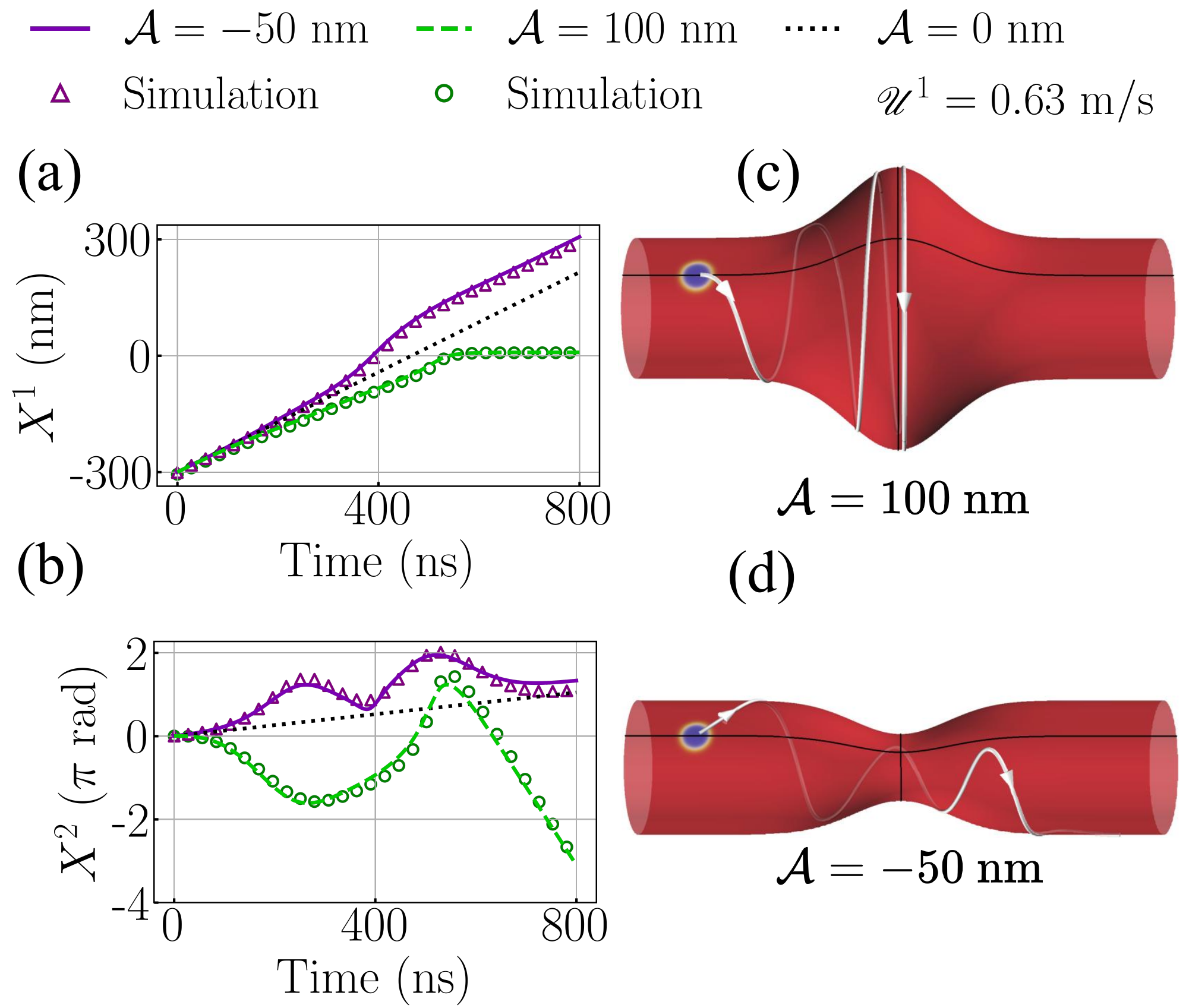}
  \caption{Skyrmion dynamics at $\mathscr{U}^1=0.63~\mathrm{m/s}$, $\alpha=0.02$, and $\beta=0.5$ propagating along a MNT with $\mathcal{B}=\mathcal{R}=100$ nm. (a,b) Skyrmion position as a function of time. (c) a pinned state on a BN and (d) back-and-forth oscillation for the CN.}
    \label{fig:dynamics2}
\end{figure}

Due to the competition between curvature and current effects, one expects ranges of current for which the skyrmion becomes pinned along the MNT. To identify a regime of pinned rotational motion, we keep the dynamical parameters fixed at $\alpha = 0.02$ and $\beta = 0.5$ while reducing the spin-drift velocity (which is proportional to the injected current) to $\mathscr{U}^1 = 0.63\,\mathrm{m/s}$. Figure~\ref{fig:dynamics2}(a) shows the time dependence of $X^1$. For the BN geometry (green dashed line), the skyrmion becomes pinned around $X^1 \approx 10\text{--}20\,\mathrm{nm}$ after $t \approx 0.55\,\mathrm{\mu s}$. Thereafter, the skyrmion enters a state of azimuthal rotation around the MNT axis [Fig.~\ref{fig:dynamics2}(b)] with a rotation frequency $f \approx 10.6\,\mathrm{MHz}$. The resulting trajectory is depicted in Fig.~\ref{fig:dynamics2}(c). In contrast, the CN geometry (purple line) still exhibits a linear time dependence of $X^1$ accompanied by an oscillatory $X^2$ motion. However, under these driving conditions, the skyrmion in the CN geometry undergoes an azimuthal back-and-forth motion similar to that observed in the BN geometry at higher currents, as shown in Fig.~\ref{fig:dynamics2}(d). Consequently, the characteristic skyrmion trajectory can be engineered in both systems by tuning the applied current, owing to the difference in the magnitude of the curvature-induced force.

\begin{figure}
    \centering
    \includegraphics[width=0.9\linewidth]{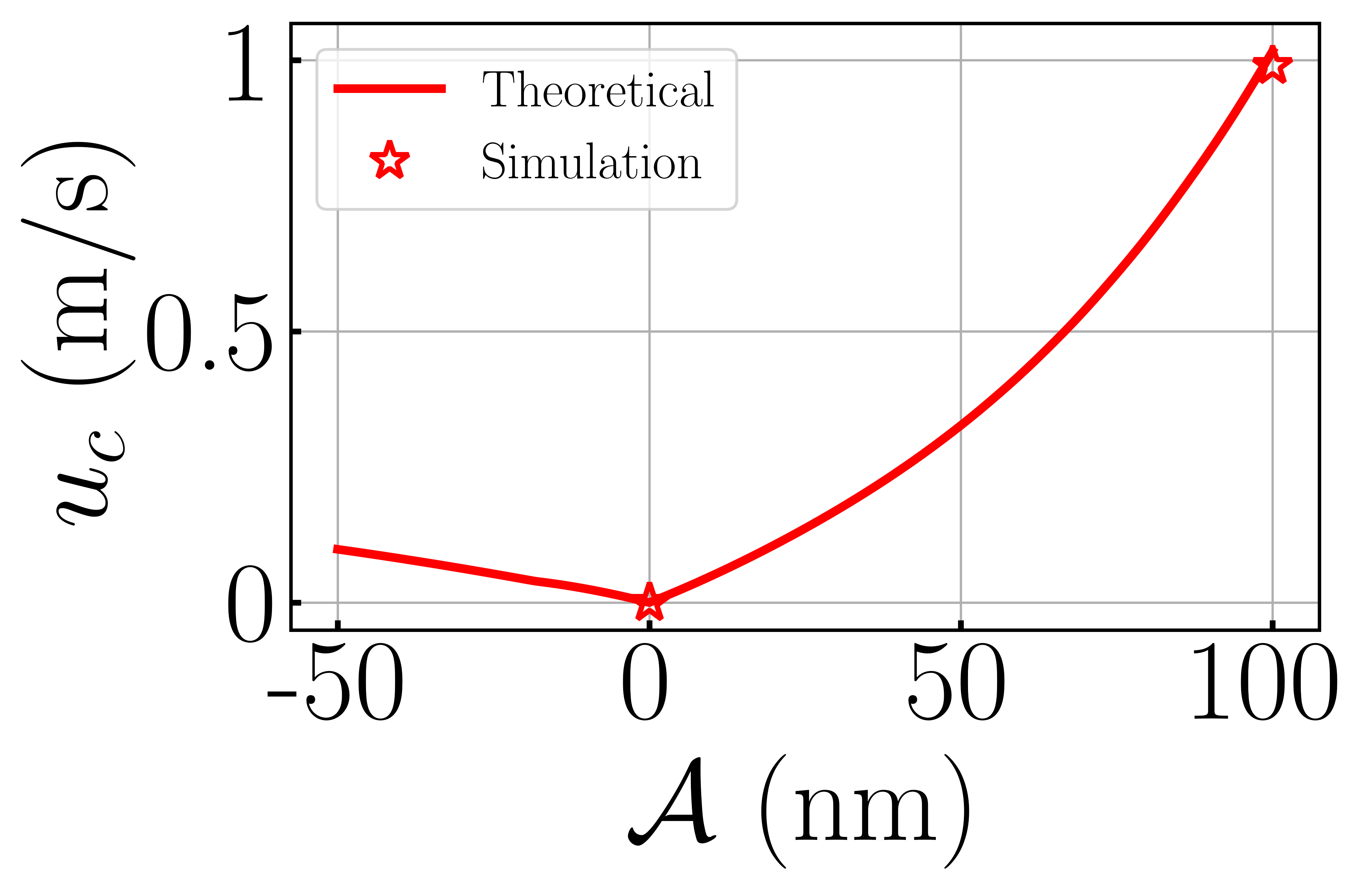}
    \caption{Critical current $\mathscr{U}_c$ for Néel-skyrmion pinning from a MNT. The red curve shows the analytical prediction for a BN characterized by $\mathcal{B}=\mathcal{R}=100~\mathrm{nm}$.}
    \label{fig:uc}
\end{figure}

These results indicate the existence of a critical current  $\mathscr{U}_\mathrm{c}$, defined as the threshold below which the skyrmion remains pinned and cannot propagate into the uniform region of the MNT, where the mean curvature reaches $\mathscr{H} = \mathrm{const}$ for $X^1 > 0$. For $\mathscr{U}^1 > \mathscr{U}_\mathrm{c}$, the skyrmion propagates into this asymptotic region. The critical current can be determined from the condition $\dot{X}^1 = 0$, which marks the onset of skyrmion pinning. Applying this condition to Eq.~\eqref{eq:diff}, we obtain the relation:

\begin{equation}
\label{eq:u_c-new}
\mathscr{U}^1\left[\frac{G^2}{D}+\alpha\beta\left(D+D_{11}^u\right)\right] =-\alpha F_1\left[1+\frac{\mathcal{A}e^{-\frac{(X^1)^2}{\mathcal{B}^2}}}{\mathcal{R
}}\right],
\end{equation}

\noindent
where $F_1 = F_1(X^1)$ and $D_{11}^u = D_{11}^u(X^1)$ are coordinate-dependent. The value $\mathscr{U}_\mathrm{c}$ is defined as the maximum value of $\mathscr{U}^1$ for which Eq.~\eqref{eq:u_c-new} has a solution.



Figure~\ref{fig:uc} shows $\mathscr{U}_\mathrm{c}$ as a function of $\mathcal{A}$ for fixed $\mathcal{B} = \mathcal{R} = 100\,\mathrm{nm}$, where the solid line denotes the analytical prediction, and the stars depict the micromagnetic simulation results. For $\mathcal{A} \in [0, 100]\,\mathrm{nm}$, $\mathscr{U}_\mathrm{c}$ exhibits a nonlinear dependence and reaches a maximum threshold of $\mathscr{U}_\mathrm{c} \approx 1.0\,\mathrm{m/s}$ at $\mathcal{A} = 100\,\mathrm{nm}$, consistent with the pinning observed at $\mathscr{U}^1 \approx 0.63\,\mathrm{m/s}$ in Fig.~\ref{fig:dynamics2}(c). Conversely, for $\mathcal{A} \in [-50, 0]\,\mathrm{nm}$, $\mathscr{U}_\mathrm{c}$ drops below the BN reference values, decreasing from $\mathscr{U}_\mathrm{c} \approx 0.10\,\mathrm{m/s}$ at $\mathcal{A} = -50\,\mathrm{nm}$ to zero as $\mathcal{A} \to 0$. This reduced threshold accounts for the skyrmion overcoming the pinning potential and propagating across the region shown in Fig.~\ref{fig:dynamics2}(d).

\subsection{Curvature-current coupling effect}

\begin{figure}
\centering
\includegraphics[width=0.9\linewidth]{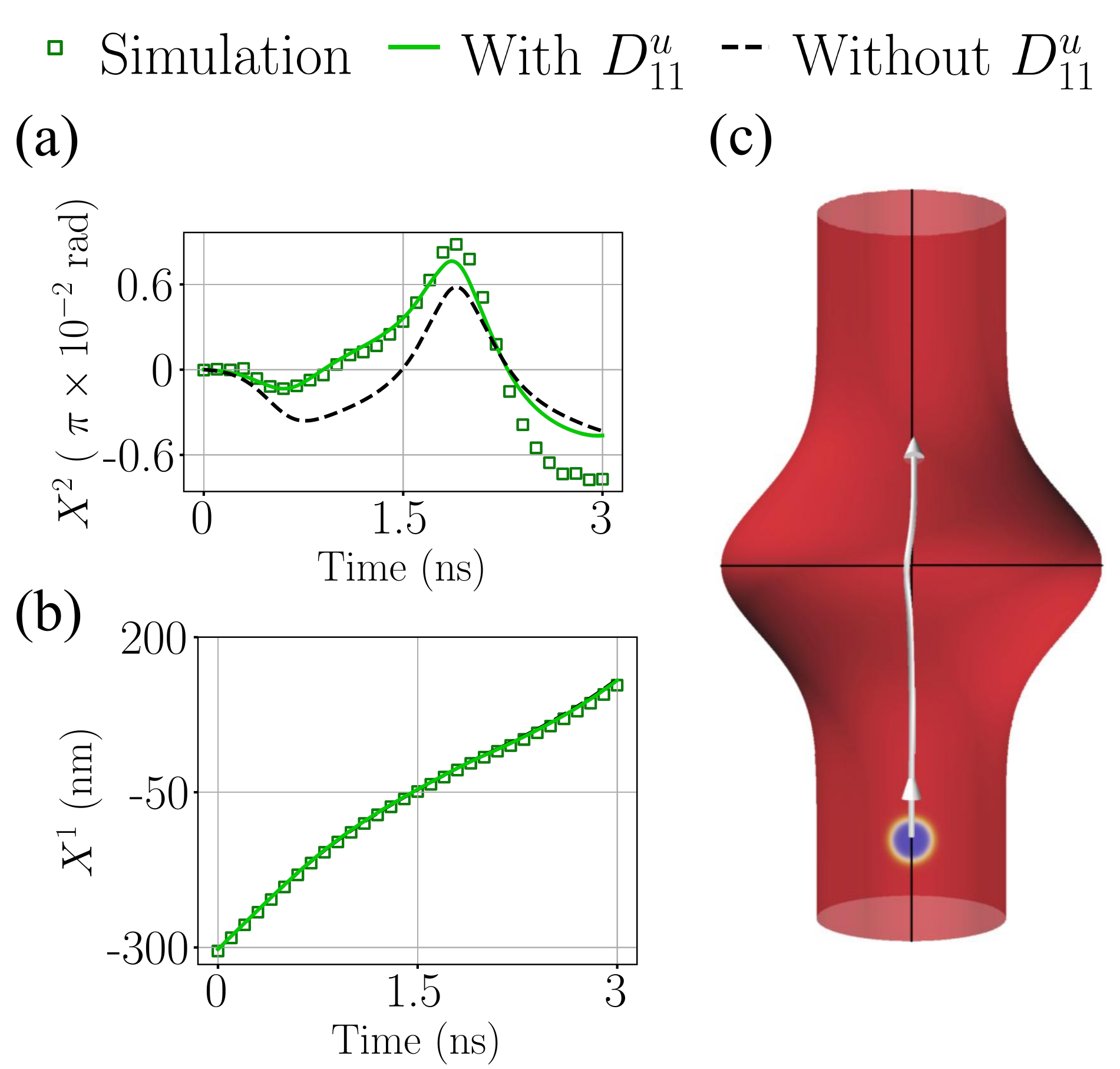}
\caption{ Influence of the CCD contribution on the skyrmion trajectory for $\alpha = \beta = 0.5$ at an applied current of $\mathscr{U}^1 = 210.8\,\mathrm{m/s}$. (a) Azimuthal coordinate $X^2$ and (b) arc-length coordinate $X^1$ versus time. Black dashed lines show analytical predictions without the CCD tensor, whereas green solid lines include it. Green squares indicate micromagnetic simulation results. (c) Skyrmion trajectory on the nanotube surface over $3\,\mathrm{ns}$ for a NT with $\mathcal{R}=\mathcal{A}=\mathcal{B}=100$ nm.
}
\label{fig:cc}
\end{figure}

To quantify the contribution of the CCD term ($D_{11}^\mathrm{u}$) in Eq.~\eqref{Thiele-Costilla}, we analyze skyrmion propagation for $\alpha = \beta = 0.5$ at an applied current of $\mathscr{U}^1 = 210.8\,\mathrm{m/s}$ in the BN geometry. Figure~\ref{fig:cc}(a) shows the effect of the CCD contribution on the azimuthal coordinate $X^2$: including $D_{11}^\mathrm{u}$ shifts $X^2$ only slightly relative to omitting it, with a negligible relative amplitude of $\sim 10^{-2}$. Likewise, the arc-length coordinate $X^1$ in Fig.~\ref{fig:cc}(b) is virtually unaffected by the CCD term. Consequently, the skyrmion follows an almost straight trajectory along the BN surface [Fig.~\ref{fig:cc}(c)]. These results show that current--curvature coupling associated with the CCD tensor is suppressed here because the current aligns with the mean-curvature gradient. Thus, the CCD contribution depends not only on a curvature gradient, but also on the relative orientation between the applied current and the geometry~\cite{costilla}. Micromagnetic simulation results (symbols) agree well with the analytical predictions (lines) in Figs.~\ref{fig:cc}(a) and (b).

\section{Conclusions}

In summary, we determined the current-driven dynamics of N\'eel skyrmions in modulated magnetic nanotubes (MNTs) using an analytical model based on the generalized Thiele equation in Geodesic Planar Coordinates (GPC) and finite-element micromagnetic simulations. We found that the curvature gradient of the MNT geometry creates an effective potential landscape and a curvature-induced force. In the absence of current and dissipation, this force drives spontaneous azimuthal rotation with a position-dependent direction and frequency. Under spin-polarized currents, skyrmion transport exhibits a threshold behavior: below a critical current, the skyrmion remains axially pinned in $X^1$ while rotating steadily in azimuth; above this threshold, it overcomes the energy barrier, yielding linear axial motion accompanied by nonlinear, geometry-dependent oscillations in the azimuthal coordinate $X^2$. Moreover, the contribution of the curvature-induced current-driven damping (CCD) tensor is nearly suppressed when the current is applied parallel to the mean-curvature gradient.

Overall, these results show that spatial modulations in tubular geometries allow engineering pinning potentials, controlling skyrmion trajectories, and designing advanced 3D spintronic devices.

\section*{Acknowledgments}
We thank the Brazilian agencies Capes (Grant no. 001) and CNPq (300324/2026-0) for financial support. In Chile, the authors acknowledge support from CEDENNA under grant CIA250002 from ANID. VK acknowledges support from W{\"u}rzburg-Dresden Cluster of Excellence ctd.qmat – Complexity, Topology and Dynamics in Quantum Matter (EXC 2147, project-id 390858490). KY acknowledges support from the Deutsche Forschungsgemeinschaft (DFG, German Research Foundation) through the grant No. YE 232/2-1.


%

\appendix
\onecolumngrid
\section{General expression for $\mathcal{B}_c$}\label{AppPseudo}

\begin{figure}
    \centering
\includegraphics[width=0.4\linewidth]{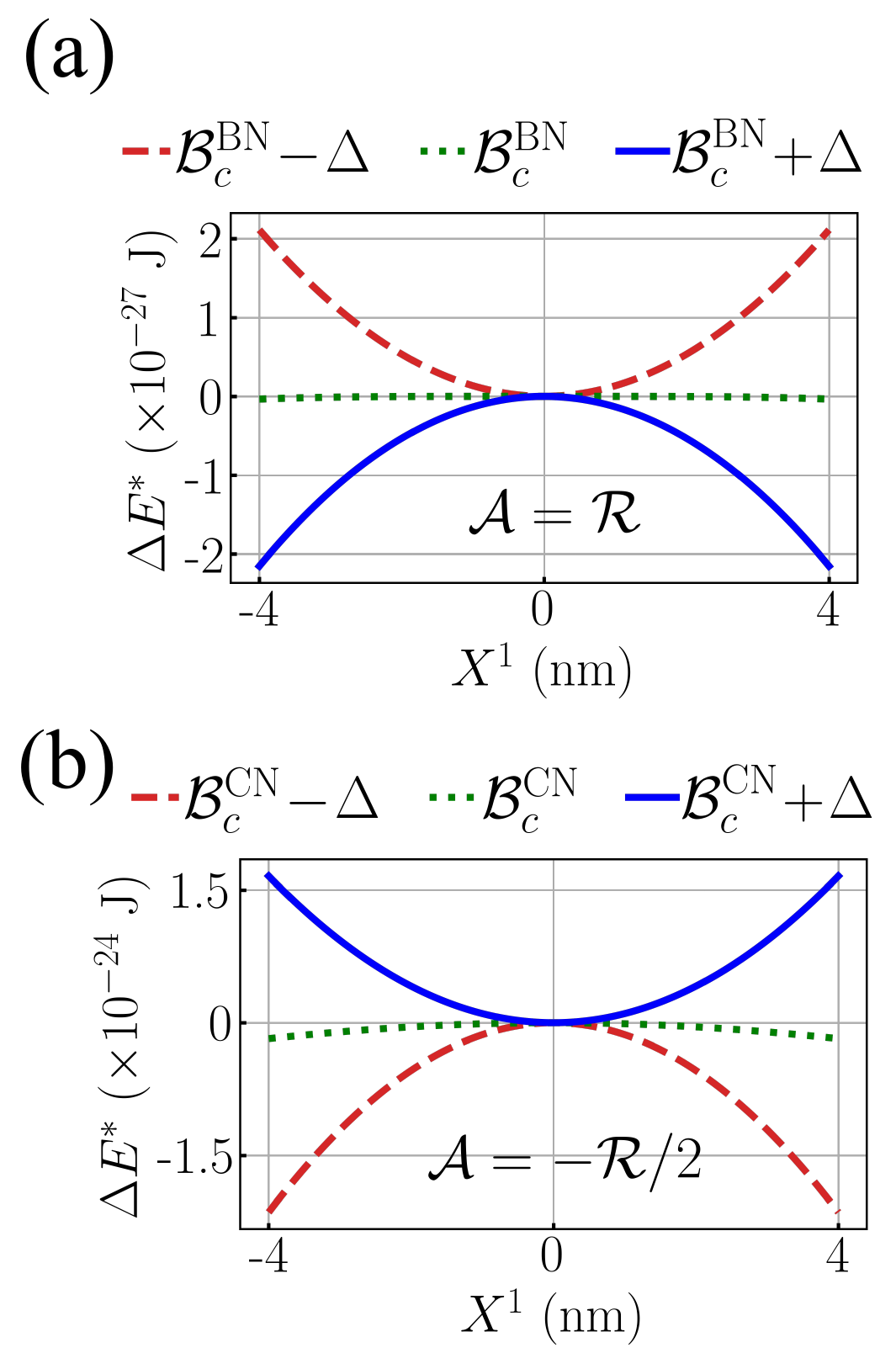}
    \caption{ Critical characteristic length $\mathcal{B}_\mathrm{c}$ for the (a) BN and (b) CN geometries, showing the inversion of the skyrmion potential at $s = 0$ for small deviations $\mathcal{B}_\mathrm{c} \pm \Delta$ around the critical value, with $\Delta = 1\,\mathrm{nm}$. The slight tilt of the green dotted curve in (b) reflects the wider axial range shown compared with (a).}  
    \label{fig:Bc}
\end{figure}

Because the skyrmion energy profile on a BN depends on $\mathcal{B}$, we determine the critical characteristic length $\mathcal{B}_\mathrm{c}$ at which $\Delta E$ transitions from a local maximum to a local minimum at $X^1 = 0$. This threshold follows from the inflection condition $\Delta E''(0) = 0$, giving


\begin{equation}
    \mathcal{B}_{\text{c}}(\mathcal{A}, \mathcal{R}) = \sqrt{(\mathcal{R}+\mathcal{A})\left[3\mathcal{R}+4\mathcal{A}+\sqrt{(3\mathcal{R}+4\mathcal{A})^2+12\mathcal{A}^2}\right]}.
\end{equation}

Figure~\ref{fig:Bc} shows the skyrmion energy profile near the critical regime for different values of $\mathcal{B}$. For $\mathcal{B} = \mathcal{B}_\mathrm{c}^{\textsc{bn}} \mp \Delta$, where $\Delta = 1\,\mathrm{nm}$ is a small deviation from the critical threshold, the energy at $X^1 = 0$ in the BN geometry forms a local minimum for $-\Delta$ and a local maximum for $+\Delta$. A similar inversion of extrema occurs in the CN geometry, where $\mathcal{A} = -50\,\mathrm{nm}$ and $\mathcal{R} = 100\,\mathrm{nm}$ give a critical width of $\mathcal{B}_\mathrm{c}^{\textsc{cn}} \approx 122.37\,\mathrm{nm}$ for the same offset $\Delta$. Finally, the slight slope of the green dotted curve in panel~(b) is a scale effect from the wider axial range shown; over a narrower range, it approaches the nearly flat behavior seen in panel~(a).

\end{document}